\documentclass[%
 reprint,
 superscriptaddress,
 amsmath,amssymb,
 aps,
 prl,
]{revtex4-2}

\usepackage{graphicx}
\usepackage{bm}
\usepackage[dvipsnames]{xcolor}  
\usepackage{tikz,soul}
\usepackage[compat=1.1.0]{tikz-feynman}
\usepackage{braket} 
\usepackage{float}
\newcommand{\OIST}{\raisebox{-0.08em}{\includegraphics[height=0.8em]{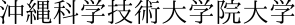}}}

\newcommand{\action}{\vartriangleright}
\newcommand*\del{\partial}
\newcommand*\Tr{\text{Tr}}
\newcommand*\ext{\mathrm{ext}}
\newcommand*\dr{\mathrm{dr}}
\newcommand*\intr{\mathrm{int}}

\soulregister\cite7 \soulregister\eqref7 \soulregister\ref7
\usepackage{hyperref}

\begin{document}


\title{Infrared Triangle at Finite Distance}

\author{Philipp A.~H\"ohn}
\email{philipp.hoehn@oist.jp}
\author{Francesco Sartini}
\email{francesco.sartini@oist.jp}
\affiliation{Qubits and Spacetime Unit, Okinawa Institute of Science and Technology \emph{(}\OIST\emph{)}, 1919-1 Tancha, Onna-son, Kunigami-gun, Okinawa, Japan 904-0495}
\author{Jesse Woods}
\email{jesse.woods@unibe.ch}
\affiliation{Albert Einstein Center for Fundamental Physics, Institute for Theoretical Physics, University of Bern, Sidlerstrasse 5, CH-3012 Bern, Switzerland}

\date{\today}

\begin{abstract}
We show an avatar of the ``infrared triangle'' of asymptotic symmetries, soft theorems, and the memory effect, on subregions in non-Abelian gauge theory. Non-local dressings, built from the gauge field on the finite boundary and null Wilson lines to asymptotic infinity, define a group-valued Goldstone mode through which an electric corner symmetry, a finite-distance soft factor, and memories manifest. Each linking edge holds in a specific regime. The asymptotic triangle is recovered in an ordered large-lab limit.

\end{abstract}

\maketitle


\section{Introduction}
 As charged observables in gauge theory must be non-local, given a boundary, there will be many with support on both a region and its complement. This poses a challenge to excising a subregion and computing its entanglement entropy, for one has to decide which degrees of freedom to assign to it. This has given rise to several notions of edge modes \cite{Donnelly:2014fua,Donnelly:2015hxa,Donnelly:2016auv,Geiller:2019bti,Carrozza:2021gju,Araujo-Regado:2024dpr,Ball:2024hqe,Ball:2024gti,Fewster:2025ijg,Fewster:2026svl,Araujo-Regado:2026ohy,Hoehn:2025pmx,Gomes:2016mwl,Gomes:2018dxs,Gomes:2019xto,Riello:2021lfl,Chen:2023tvj,Chen:2024kuq,Shimizu:2026zug,Shimizu:2026wjz,Borsboom:2026xrd,Freidel:2015gpa,Wieland:2017cmf,Speranza:2017gxd,Geiller:2017xad,Freidel:2020xyx,Freidel:2020svx,Freidel:2020ayo,Carrozza:2022xut,Kabel:2023jve,Donnelly:2022kfs,Donnelly:2020xgu,Ciambelli:2021nmv,Freidel:2023bnj,Ciambelli:2022vot,Ciambelli:2023mir,Klinger:2023tgi,AliAhmad:2024vdw,Araujo-Regado:2025ejs,Langenscheidt:2024nyw,Wieland:2020gno,Giesel:2024xtb}, which often are new boundary degrees of freedom that retain some cross-cut information and induce physical boundary symmetries akin to their asymptotic counterparts.

Gauge transformations with support at the infinite boundary yield the asymptotic symmetry group. This is one corner of the infrared (IR) triangle in gauge theory and gravity, the others being memory effects and soft theorems. The triangle demonstrates the richness of gauge theory in the IR, and has been studied in many contexts \cite{Weinberg:1965nx, Strominger:2013lka, Kapec:2014zla, Strominger:2014pwa, He:2014cra, Campiglia:2015qka,Campiglia:2016hvg,Campiglia:2017mua,Campiglia:2019wxe, Pasterski:2015zua,Pasterski:2015tva,Pasterski:2016qvg,Strominger:2017zoo,Laddha:2017vfh, Pasterski:2017kqt,Pate:2017vwa, Kapec:2017tkm, He:2019jjk, Raclariu:2021zjz,Pasterski:2021rjz,He:2024ddb,He:2024skc,Nagy:2024dme,Nagy:2025hip,Prabhu:2022zcr,Prabhu:2024lmg}. The elements have tangible physical consequences. The memory effect captures the permanent change of a system passed by radiation. Soft theorems encode universal behaviour of scattering processes at low energy. Asymptotic symmetries lead to nontrivial conserved charges and representations, which constrain physical processes \cite{Bekaert:2024uuy,Donnay:2026urd}.

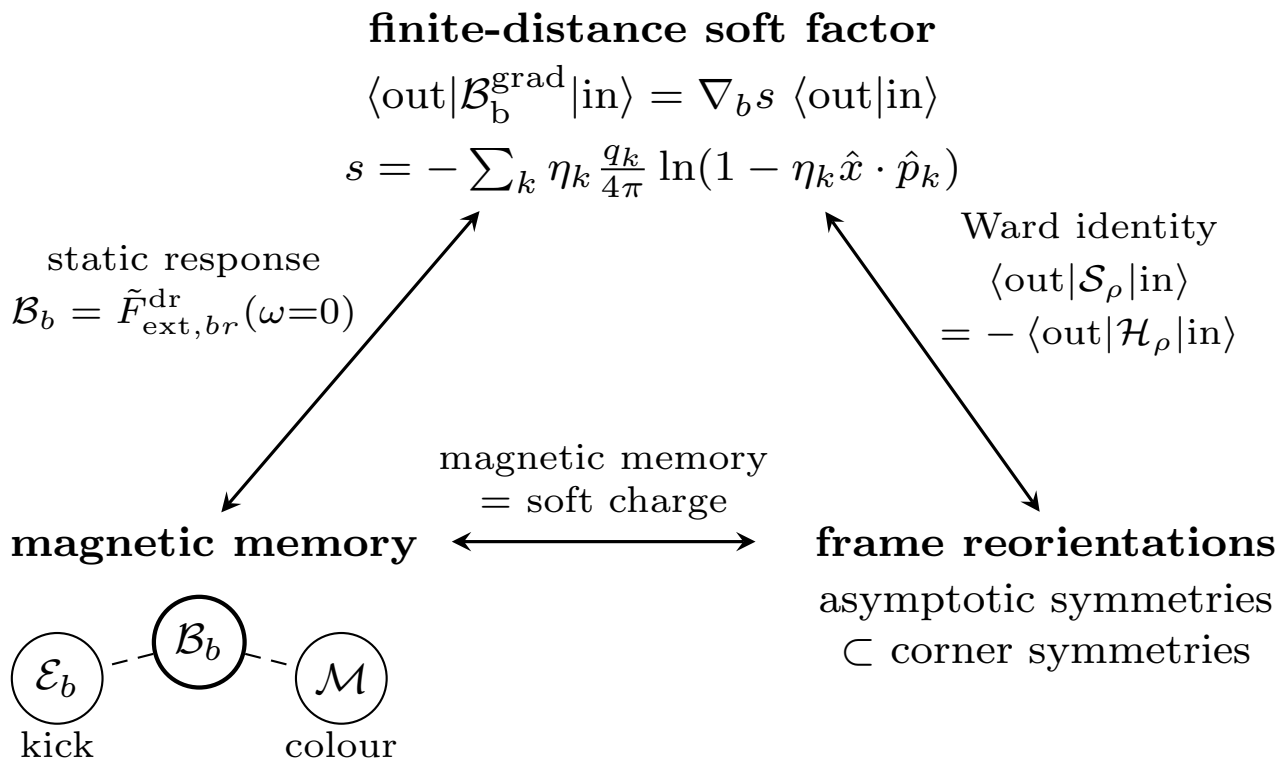
\begin{figure}[H]
\centering
\begin{tikzpicture}[x=1cm,y=0.7cm,
    every node/.style={align=center,font=\footnotesize,inner sep=1pt},
    lbl/.style={font=\scriptsize,inner sep=1pt},
    edge/.style={<->,>=stealth,semithick,shorten <=2pt,shorten >=2pt},
    mem/.style={circle,draw,minimum size=0.6cm,inner sep=0pt}]
  \node[anchor=south] (T) at (4.3,3.0)
    {\textbf{finite-distance soft factor}\\[3pt]
     $\braket{\rm out|\mathcal{B}^{\rm grad}_b|\rm in}=\nabla_b s\,\braket{\rm out|\rm in}$\\[4pt]
     $s=-\sum_k\eta_k\frac{q_k}{4\pi}\ln(1-\eta_k\hat{x}\cdot\hat{p}_k)$};
  \node[anchor=north] (M) at (1.4,0) {\textbf{magnetic memory}};
  \node[anchor=north] (S) at (6.9,0)
    {\textbf{frame reorientations}\\[1pt]
     asymptotic symmetries\\$\subset$ corner symmetries};
  \node[mem,thick] (B) at (1.3,-1.15) {$\mathcal{B}_b$};
  \node[mem] (N) at ([shift={(-160:1.0)}]B) {$\mathcal{E}_b$};
  \node[anchor=north,lbl] at (N.south) {kick};
  \node[mem] (C) at ([shift={(-20:1.0)}]B) {$\mathcal{M}$};
  \node[anchor=north,lbl] at (C.south) {colour};
  \draw[densely dashed] (B) -- (N) (B) -- (C);
  \draw[edge] (2.9,-0.2) -- node[lbl,above=3pt]
    {magnetic memory\\$=$ soft charge}
    (5.05,-0.2);
  \draw[edge] (M.north) -- node[lbl,above left=0pt,pos=0.55]
    {static response\\[2pt]$\mathcal{B}_b=\tilde F^{\rm dr}_{{\rm ext},br}(\omega{=}0)$}
    ([xshift=-1.1cm]T.south);
  \draw[edge] (S.north) -- node[lbl,above right=0pt,pos=0.5]
    {Ward identity\\[2pt]$\braket{\rm out|\mathcal{S}_\rho|\rm in}$\\[2pt]$=-\braket{\rm out|\mathcal{H}_\rho|\rm in}$}
    ([xshift=1.1cm]T.south);
\end{tikzpicture}
\caption{Triangle on the lab, relating magnetic memory, electric corner symmetries (dressing frame reorientations) and the finite-distance soft factor.}
\label{fig:triangle}
\end{figure}

A natural question is to what extent these properties of the deep infrared hold at generic boundaries. In part, this was realised explicitly in \cite{Araujo-Regado:2024dpr} for Maxwell theory via their subregion memory. In this work, we establish a new complete infrared triangle that holds for subregions in non-Abelian gauge theory, seen in Figure \ref{fig:triangle}. The key components are dressing frame reorientations, which describe the colour orientation of the lab relative to an internal reference at infinity; the magnetic memory, which is the time-integrated tangential magnetic field on the boundary; and the finite-distance soft factor, which depends on the crossing points of particles through the boundary, rather than their velocities. The edges of the triangle are weaker than in the asymptotic case, holding only in particular regimes (see Table \ref{tab:regimes}); nonetheless, the full triangle is recovered at null infinity.

\begin{table*}[t]
\caption{\label{tab:regimes}The three edges of the infrared triangle in each regime.}
\footnotesize
\begin{ruledtabular}
\begin{tabular}{p{0.14\textwidth}p{0.30\textwidth}p{0.22\textwidth}p{0.24\textwidth}}
\raggedright Regime & \raggedright Memory and Symmetry & \raggedright Symmetry and Soft Theorem & \raggedright Memory and Soft Theorem\tabularnewline
\colrule
\raggedright on $\Gamma$, window $(t^-,t^+)$ & \raggedright $\mathcal{B}$ is the soft charge and for a prescribed current, generates the reorientations & \raggedright none & \raggedright none\tabularnewline[3pt]
\raggedright on $\Gamma$, over all times at fixed $r_{\rm lab}$ & \raggedright none & \raggedright the Ward identity gives the static response & \raggedright $\mathcal{B}_b=\tilde{F}^{\dr}_{\ext,br}(0)$; for massive charges, the soft factor of $\tilde{F}^{\dr}_{\ext,br}(\omega)$ interpolates from $s$ to Weinberg's
\tabularnewline[3pt]
\raggedright along the extrinsic frame & \raggedright $\mathcal{N}+\mathcal{R}$ is the soft part of $Q_\rho^\mathcal{I}$, conjugate to the asymptotic Goldstone; $\mathcal{N}-\mathcal{R}$ fixes $\hat{\Phi}$ & \raggedright for charges dressed with the extrinsic frame, the reorientation Ward identity is the large gauge Ward identity & \raggedright  $s$ is the soft factor; a change of frame gives Weinberg's \tabularnewline[3pt]
\raggedright ordered large-lab limit & \raggedright $\mathcal{R}\to0$; $\mathcal{B}$, the Goldstone shift, and $\mathcal{N}$ coincide; $\mathcal{M}$ becomes the asymptotic colour memory & \raggedright the asymptotic Ward identity with antipodal matching & \raggedright Weinberg's soft theorem\tabularnewline
\end{tabular}
\end{ruledtabular}
\end{table*}

The ingredients that make these statements possible are non-local dressing fields, which define gauge invariant quantities. There are two important kinds: the intrinsic edge mode \cite{Araujo-Regado:2024dpr,Araujo-Regado:2025ejs}, constructed from the degrees of freedom on the boundary, and the extrinsic edge mode \cite{Carrozza:2021gju,Araujo-Regado:2024dpr,Araujo-Regado:2025ejs}, constructed from Wilson lines attached to the boundary that run along null rays to asymptotic infinity. The relative difference between these two dressings  is a Goldstone mode, parametrising the electric boundary symmetry (dressing frame reorientations), from which the triangle follows. The construction is subtle due to the Gribov obstruction - our companion paper~\cite{Woods:2026seym} gives the full treatment, addresses some existing postulations in the literature, and contrasts our construction with recent works~\cite{Susskind:2015hpa,Mirbabayi:2016xvc,Raclariu:2026mfs,Feleppa:2026inb}.

\section{Frames and Dressings}
The central ingredient to our construction is dressings, which yield gauge-invariant composite fields. This idea is due to Dirac \cite{Dirac:1955uv}, who dressed electrons with a factor built from the electromagnetic gauge field
\begin{equation}
    \psi^{\dr}(x)=\exp\left(-\int_x^\infty  A \right)\psi(x),
 \end{equation}
obtaining a gauge-invariant object. In a ``substantial''~\cite{Francois:2014ntu} gauge theory, a dressing, or dynamical reference frame~\cite{Carrozza:2021gju,Araujo-Regado:2024dpr,Hoehn:2025pmx}, is a group-valued functional $U[A]$, such that under $g\in\mathcal{G}$ of the gauge group, $U[A]$ transforms as $g\action U[A]=gU$, supposing
\begin{equation}
    g\action A=gAg^{-1}+gdg^{-1},
\end{equation}
so that the composite object
\begin{equation}
    A^{\dr}=U^{-1}AU+U^{-1}dU
\end{equation}
is gauge invariant~\footnote{Here, we use canonically normalised anti-hermitian generators, and absorb the gauge coupling into $A$. We work in mostly plus signature. In Maxwell theory, we use real-valued fields.}. Such an object is sometimes assumed to exist~\cite{Chen:2008ag,Chen:2009mr,Lorce:2012rr,Leader:2013jra}. This is not necessarily true, as dressing is equivalent to gauge fixing, which is inhibited by the Gribov obstruction~\cite{Gribov:1977wm}. A gauge condition can intersect an orbit more than once at Gribov copies, as seen explicitly for the BPST instanton~\cite{Baulieu:1996kb}.

Let us consider a lab, a ball of radius $r_{\rm lab}$ with spatial slices $\Sigma_t$ and boundary $\del\Sigma_t$, sweeping out a timelike wall $\Gamma$. The lab is open, allowing charges and radiation to cross. We write $u=t-r$ for the retarded time. We construct two distinct dressings, the \textit{intrinsic} and \textit{extrinsic} edge mode frames. The former, $U_{\intr}[A]$, is defined by solving the condition
\begin{equation}\label{eq:coulombframe}
    \nabla^a A_a^{\dr}{}_{\intr}|_{\del \Sigma}=0
\end{equation}
order by order in the gauge coupling. To do so requires careful treatment of the zero mode, lest the phase space fail to be gauge invariant, and necessitates the choice of an arbitrary base point $x_0\in \del\Sigma$ to fix $U_{\intr}(x_0)=\mathbb{I}$. Removing this implicitly imposes that the region is colour-neutral and yields an incorrect intrinsic phase space~\cite{Woods:2026seym}. Fixing leaves a residual global rotation: for $g\in\mathcal{G}$, $g\action U_{\intr}[A]=gU_{\intr}[A]g^{-1}(x_0)$, and so $g\action A^{\dr}_{\intr}=g(x_0)A^{\dr}_{\intr}g(x_0)^{-1}$. A similar base point arises on the lattice~\cite{Araujo-Regado:2025ejs}. Physical observables must be invariant under this rotation, necessitating bilocal, or two-sided dressings.

The extrinsic edge mode frame is simply $U_{\ext}(x)[A]=W(x,x_\infty(x))[A]$, where $x_\infty(x)\in\mathcal{I}^+_-$ is the endpoint of the Wilson line $W(x,y)[A]=\mathcal{P}\exp\left(-\int_y^xA\right)$ which runs along two segments, the null ray from $x\in \del\Sigma_t$ to future null infinity $\mathcal{I}^+$, then down to its past end $\mathcal{I}^+_-$ as in \cite{Araujo-Regado:2024dpr} (see also \cite{Carrozza:2021gju}). This is a functional of data exterior to the region alone and exhibits no obstruction. Under gauge transformations,
\begin{equation}
    g\action U_{\ext}=g U_{\ext}g(x_\infty)^{-1}\,,
\end{equation}
as desired for transformations trivial at $\mathcal{I}^+_-$, and allows us to construct $A_{\ext}^{\dr}$. 

Note that both frames define a gauge-invariant phase space by addressing the corner ambiguity~\cite{Woods:2026seym}.

\section{The Goldstone Mode and Reorientation Charges}
We define the group-valued \textit{Goldstone} field on the lab boundary
\begin{equation}
    \hat{\Phi}\equiv U_{\ext}(x_0)^{-1}U_{\intr}^{-1}U_{\ext}:\del \Sigma_t\to G.
\end{equation}
This parametrises the difference between the two dressed gauge fields,
\begin{equation}
    A_{\ext}^{\dr}=\hat{\Phi}^{-1}U_{\ext}(x_0)^{-1}A^{\dr}_{\intr}U_{\ext}(x_0)\hat{\Phi}+\hat{\Phi}^{-1}d\hat{\Phi},
\end{equation}
generalising the Maxwell~\cite{Araujo-Regado:2024dpr} and lattice~\cite{Araujo-Regado:2025ejs} cases. Performing a large gauge transformation with support in the complement of $\Sigma_t$, we have a physical \textit{frame reorientation} symmetry
\begin{equation}\label{eq:cornersymmetry}
    h\action U_{\ext}= U_{\ext}h,\quad h=g(x_\infty)^{-1}, \quad A|_{\Sigma}\mapsto A|_{\Sigma}
\end{equation}
which the Goldstone parametrises, $h\action \hat{\Phi}=h(x_0)^{-1}\hat\Phi h$. Distinctly, it is a right action on $U_{\ext}$ and leaves the undressed field, and hence the intrinsic frame, invariant. The symmetry yields a set of electric charges on the extrinsic phase space, given by \cite{Carrozza:2021gju,Donnelly:2016auv,Woods:2026seym}
\begin{equation}\label{eq:Qrho}
  Q_\rho=\int_{\del \Sigma}\Tr\left(\rho\,U_{\ext}^{-1}EU_{\ext}\right)\,,
\end{equation}
where $\rho$ is a time-independent function and $E$ is the \textit{electric field} $E\equiv -\frac{2}{g_{YM}^2}\star F$ (on $\partial\Sigma$). The asymptotic symmetries, large gauge transformations at $\mathcal{I}^+_-$ generated by $Q_\rho^\mathcal{I}=\int_{\mathcal{I}^+_-}\Tr(\rho E)$, are a subset of reorientations~\cite{Araujo-Regado:2024dpr,Woods:2026seym}.

At $\mathcal{I}^+_{\pm}$, the dressed connection is pure (large) gauge 
\begin{equation}\label{eq:Abdry}
    A^{\dr}_{\ext,a}|_{\mathcal{I}^+_{\pm}}=(\Phi^{\pm}_\infty)^{-1}\del_a \Phi^{\pm}_\infty,
\end{equation}
with $\Phi^{-}_\infty$ the asymptotic Goldstone mode and $\Phi^+_\infty(\Phi^-_\infty)^{-1}$ the asymptotic colour memory~\cite{Pate:2017vwa}. We normalise $\Phi_{\infty}^{\pm}(\hat{x}_0)=\mathbb{I}$ with $\hat{x}_0$ at the same angle as $x_0$ on $\del\Sigma$, such that under large gauge transformations $\Phi^\pm_\infty\mapsto g(\hat{x}_0)\Phi^{\pm}_\infty g^{-1}$. As $A^{\dr}_{\ext,r}=0$ along null rays, integrating \eqref{eq:Abdry} along $\mathcal{I}^+$ up to $u=t-r_{\rm lab}$, then in along the null ray to $\del \Sigma_t$ gives
\begin{equation}\label{eq:AbdryGS}
A^{\dr}_{\ext,a}\big|_{\del\Sigma_t}=(\Phi^-_\infty)^{-1}\del_a\Phi^-_\infty+\mathcal{K}_a,
\end{equation}
with
\begin{equation}
   \mathcal{K}_a=\mathcal{N}_a -\mathcal{R}_a,
\end{equation}
\begin{equation}\label{eq:nara}
     \mathcal{N}_a=\int_{-\infty}^uF^{\dr}_{\ext,ua}du'\big|_{\mathcal{I}^+},\quad \mathcal{R}_a=\int_{r_{\rm lab}}^\infty F^{\dr}_{\ext,ra}dr.
\end{equation}
By covariance of $U_{\intr}[A]$, $\hat\Phi=U_{\intr}[A_{\ext}^{\dr}]^{-1}$, and \eqref{eq:AbdryGS} gives 
\begin{eqnarray}\label{eq:Phidef3}
    \hat{\Phi}=U_{\intr}\big[\Phi^-_\infty\mathcal{K}(\Phi^-_\infty)^{-1}\big]^{-1}\Phi^-_\infty,
\end{eqnarray}
which relates our Goldstone to the asymptotic data. 

The charges \eqref{eq:Qrho} are generally not conserved, but rather obey a balance law (see \cite{Carrozza:2022xut} for the gravity case). From the time integral of the radial Yang-Mills equation on $\Gamma$ between $t^\pm$, we define
\begin{equation}\label{eq:balance_YM}
\begin{split}
    \nabla^b\mathcal{B}_b&=\left[r_{\rm lab}^2F^{\dr}_{\ext,tr}\right]^{t^+}_{t^-}-\mathfrak{j}_\Gamma,\qquad \mathcal{B}_b=\int F^{\dr}_{\ext,br}\,dt,\\
    \mathfrak{j}_\Gamma&=\int\Big([A^{dr\,b}_{\ext},F^{\dr}_{\ext,br}]-r_{\rm lab}^2[A^{\dr}_{\ext,t},F^{\dr}_{\ext,tr}]\\&\qquad\quad+r_{\rm lab}^2J_{\ext}^{\dr}{}^r\Big)\,dt,
\end{split}
\end{equation}
and write the balance law, dropping the normalisation of $Q_\rho$,
\begin{equation}\label{eq:chargebalance_split}
\begin{split}
    &Q_\rho(t^+)-Q_\rho(t^-)=\mathcal{S}_\rho+\mathcal{H}_\rho,\\
    &\mathcal{S}_\rho=-\int_{\del\Sigma}\Tr\left(\nabla^b\rho\,\mathcal{B}_b\right),\quad \mathcal{H}_\rho=\int_{\del\Sigma}\Tr\left(\rho\,\mathfrak{j}_\Gamma\right),
\end{split}
\end{equation}
which are soft and hard charges, respectively. The soft part is the \textit{magnetic memory} $\mathcal{B}$, the zero-frequency tangential colour-magnetic field on $\Gamma$, and the hard part measures the colour crossing $\Gamma$, including that of the radiation itself. This split depends on the frame~\cite{Woods:2026seym}, a manifestation of subsystem relativity \cite{Araujo-Regado:2025ejs,Hoehn:2023ehz,AliAhmad:2021adn}. In the ordered limit $t^\pm=r_{\rm lab}+u^\pm$, $r_{\rm lab}\to\infty$, then $u^\pm\to\pm\infty$, the asymptotic splitting is obtained.

\section{Finite-Distance Memories}
On the subregion, the memory at $\mathcal{I}^+$ separates into three parts: the magnetic memory $\mathcal{B}$, and in addition, the (electric) kick~\cite{Araujo-Regado:2024dpr} and the shift in the Goldstone,
\begin{eqnarray}
   \mathcal{E}_b=\int F^{\dr}_{\ext,tb}\,dt, \\\Delta A^{\dr}_{\ext,b}=\mathcal{E}_b+\int D_b A^{\dr}_{\ext,t}\,dt.
\end{eqnarray}
For $r_{\rm lab}\to \infty$ then $u^\pm\to\pm\infty$, these coalesce to the asymptotic memory. Over all times, at leading order, the magnetic memory depends only on the paths of the charges, while the kick depends on their speeds and is not fixed by data on $\Gamma$. Accounting for colour precession with $V(t)=\mathcal{P}\exp\big(-\int_{t^-}^tA^{\dr}_{\ext,t}\,dt'\big)$, the kick for a charge $q_0$ at rest on $\Gamma$ is 
\begin{equation}
    \Delta p_b=2\Tr(q_0\mathcal{E}_b^V),\qquad \mathcal{E}_b^V=\int_{t^-}^{t^+}V^{-1}F^{\dr}_{\ext,tb}V\,dt.
\end{equation}
The analogue of ``memory$=$ soft charge'' is given by $\mathcal{B}$ through \eqref{eq:chargebalance_split}. Over a finite window, at leading order, for a prescribed hard current,  $\mathcal{B}$ generates the reorientations through $\Gamma$ and is conjugate to the corner connection at $t^-$~\cite{Woods:2026seym}. Over all times at fixed $r_{\rm lab}$, free radiation enters and leaves the lab, so $\delta\mathcal{B}=0$ and the magnetic memory generates nothing.

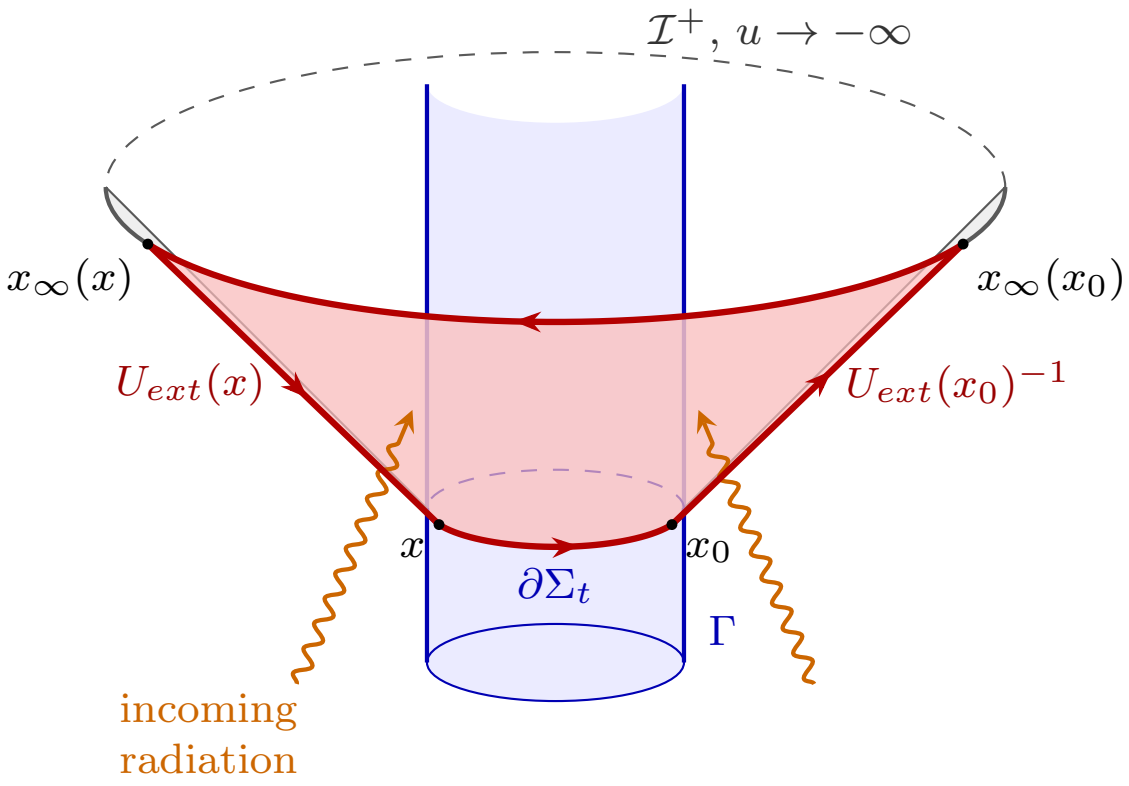
\begin{figure}[t]
\centering
\begin{tikzpicture}[>=stealth,scale=0.85,every node/.style={font=\footnotesize},
    declare function={holpx(\r,\p)=\r*cos(\p); holpy(\r,\p,\h)=\h+0.3*\r*sin(\p);},
    mid arrow/.style={postaction={decorate},decoration={markings,mark=at position #1 with {\arrow{Stealth[length=1.8mm]}}}}]
    \def\holR{3.5}\def\holH{2.5}\def\holx{-155}\def\holy{-25}
    \fill[blue!8] (-1,-1.2) -- (-1,3.3) arc[start angle=180,end angle=360,x radius=1,y radius=0.3] -- (1,-1.2)
        arc[start angle=0,end angle=-180,x radius=1,y radius=0.3] -- cycle;
    \draw[blue!70!black,thick] (-1,-1.2) -- (-1,3.3);
    \draw[blue!70!black,thick] (1,-1.2) -- (1,3.3);
    \draw[blue!70!black] (0,-1.2) ellipse[x radius=1,y radius=0.3];
    \node[blue!70!black] at (1.3,-0.95) {$\Gamma$};
    \fill[gray!25,opacity=0.5] (-1,0) -- (-\holR,\holH) arc[start angle=180,end angle=360,x radius=\holR,y radius=0.3*\holR] -- (1,0)
        arc[start angle=0,end angle=-180,x radius=1,y radius=0.3] -- cycle;
    \draw[gray!70!black] (-1,0) -- (-\holR,\holH);
    \draw[gray!70!black] (1,0) -- (\holR,\holH);
    \draw[gray!70!black,dashed] (\holR,\holH) arc[start angle=0,end angle=180,x radius=\holR,y radius=0.3*\holR];
    \draw[gray!70!black,thick] (-\holR,\holH) arc[start angle=180,end angle=360,x radius=\holR,y radius=0.3*\holR];
    \node[gray!40!black,above] at ({holpx(\holR,60)},{holpy(\holR,60,\holH)}) {$\mathcal{I}^+$, $u\to-\infty$};
    \draw[blue!70!black,dashed] (1,0) arc[start angle=0,end angle=180,x radius=1,y radius=0.3];
    \draw[blue!70!black,thick] (-1,0) arc[start angle=180,end angle=360,x radius=1,y radius=0.3];
    \node[blue!70!black] at (0,-0.6) {$\del\Sigma_t$};
    \fill[red!25,opacity=0.7]
        plot[domain=\holx:\holy,samples=40,variable=\p] ({holpx(1,\p)},{holpy(1,\p,0)})
        -- plot[domain=\holy:\holx,samples=40,variable=\p] ({holpx(\holR,\p)},{holpy(\holR,\p,\holH)}) -- cycle;
    \foreach \p in {-122,-58}{
        \draw[orange!80!black,thick,decorate,decoration={snake,amplitude=0.5mm,segment length=1.8mm,post length=1.5mm},->]
            ({holpx(3.8,\p)},{holpy(3.8,\p,-0.4)}) -- ({holpx(2.1,\p)},{holpy(2.1,\p,1.3)});
    }
    \node[orange!80!black,align=center] at (-2.7,-1.75) {incoming\\ radiation};
    \coordinate (x)  at ({holpx(1,\holx)},{holpy(1,\holx,0)});
    \coordinate (y)  at ({holpx(1,\holy)},{holpy(1,\holy,0)});
    \coordinate (xi) at ({holpx(\holR,\holx)},{holpy(\holR,\holx,\holH)});
    \coordinate (yi) at ({holpx(\holR,\holy)},{holpy(\holR,\holy,\holH)});
    \begin{scope}[red!70!black,very thick]
        \draw[mid arrow=0.55] (xi) -- (x);
        \draw[mid arrow=0.6] plot[domain=\holx:\holy,samples=40,variable=\p] ({holpx(1,\p)},{holpy(1,\p,0)});
        \draw[mid arrow=0.55] (y) -- (yi);
        \draw[mid arrow=0.55] plot[domain=\holy:\holx,samples=60,variable=\p] ({holpx(\holR,\p)},{holpy(\holR,\p,\holH)});
    \end{scope}
    \foreach \c in {x,y,xi,yi} \fill (\c) circle (1.2pt);
    \node[below left=-1pt]  at (x)  {$x$};
    \node[below right=-1pt] at (y)  {$x_0$};
    \node[below left=-1pt]  at (xi) {$x_\infty(x)$};
    \node[below right=-1pt] at (yi) {$x_\infty(x_0)$};
    \path (x) -- (xi) node[midway,left=2pt,red!60!black] {$U_{ext}(x)$};
    \path (y) -- (yi) node[midway,right=2pt,red!60!black] {$U_{ext}(x_0)^{-1}$};
\end{tikzpicture}
\caption{The loop with holonomy $H(x)$ formed by the extrinsic Wilson lines from $x$ and $x_0$, running from $\mathcal{I}^+_-$ to $x$, along $\del\Sigma_t$ to $x_0$, back out, and along $\mathcal{I}^+_-$. The strip of the null cone $u=$ const which it bounds is crossed by the incoming radiation before it reaches the lab.}
\label{fig:holonomy_loop}
\end{figure}

In Yang-Mills theory, one also has the colour memory
\begin{equation}
    \mathcal{M}=\hat{\Phi}_+\hat{\Phi}_-^{-1}
\end{equation}
which is the change in the Goldstone mode, where $\hat{\Phi}_{\pm}=\hat{\Phi}(t^{\pm})$, and the \textit{lab colour memory}
\begin{equation}
    \mathcal{M}_{\rm lab}=\hat{\Phi}_+V(t^+)\hat{\Phi}_-^{-1}
\end{equation}
which includes the precession.
Assuming $A_{\intr}^{\dr}(t^\pm)=0$, we express the shift as
\begin{equation}
    \Delta A_{\ext}^{\dr}=\hat{\Phi}^{-1}_-(\mathcal{M}^{-1}d\mathcal{M})\hat{\Phi}_{-},
\end{equation}
which reduces to the kick $\mathcal{E}$ for vanishing $A_{\ext,t}^{\dr}$. To interpret this physically, consider the infinitely long lab $t^\pm\to \pm\infty$. At late times, with no massive charges in the final state
\begin{equation}
    A_{\ext}^{\dr}|_{\del \Sigma_t}=A_{\ext}^{\dr}|_{\mathcal{I}^+_+}
\end{equation}
and so $\hat{\Phi}_+=\Phi^+_\infty$. At early times, there may be incoming radiation which is experienced by the Wilson lines, but not yet the lab. Since the lab is in the vacuum at early times, $A_{\ext}^{\dr}|_{\del \Sigma_t}$ is flat, and since
   $\Phi^-_\infty\mathcal{K}(\Phi^-_\infty)^{-1}=\Phi^-_\infty\action A^{\dr}_{\ext}\big|_{\del\Sigma_t}$, then there exists a $H$ such that
\begin{equation}
    H^{-1}dH=\Phi^-_\infty\mathcal{K}(\Phi^-_\infty)^{-1}.
\end{equation}
In fact, $H(x)$ is the holonomy of the loop in Figure \ref{fig:holonomy_loop} and 
\begin{equation}
 \hat{\Phi}_-=H\Phi^-_\infty. 
\end{equation}
This lets us write
\begin{equation}
    \mathcal{M}=\Phi^+_\infty(\Phi_\infty^-)^{-1}H^{-1}.
\end{equation}
The finite memory is thus the asymptotic memory $\Phi^+_\infty(\Phi^-_\infty)^{-1}$, which records the radiation as it leaves through $\mathcal{I}^+$, times $H^{-1}$, which records the same radiation antipodally before reaching the lab. The frame therefore sees each incoming pulse twice. For source-free radiation with the lab in the vacuum at early times, the leading exponent of $\mathcal{M}$ is twice the asymptotic memory - the factor of two observed in~\cite{Araujo-Regado:2024dpr} - while the kick vanishes at linear order and $\mathcal{M}_{\rm lab}$ is constant.

The Wilson lines composing the extrinsic frame record memories $\mathcal{N}_a$ and $\mathcal{R}_a$ of \eqref{eq:nara}. The lab $\Sigma_t$ and the lightcone $u=\text{const}$ from $\del\Sigma_t$ and $\mathcal{I}^+$ before $u$ form a Cauchy surface, on which the charge $Q_\rho^\mathcal{I}$ reorients the asymptotic Goldstone mode. By the Gauss law,
\begin{equation}\label{eq:Qframe}
\begin{split}
    Q^{\mathcal{I}}_\rho=Q_\rho(t)+\int_{\del\Sigma}\Tr\big(\nabla^a\rho\,(\mathcal{N}_a(u)+\mathcal{R}_a(t))\big)\\+\int_{\del\Sigma}\Tr\big(\rho\,(\mathfrak{j}(u)+\mathfrak{J}(u))\big),    
\end{split}
\end{equation}
where 

\begin{equation}
    \mathfrak{j}(u)=\int_{r_{\rm lab}}^\infty\left([F^{\dr}_{\ext,rb},A^{dr\,b}_{\ext}]-r^2J^{\dr}_{\ext}{}^u\right)dr,
\end{equation}
\begin{equation}
   \mathfrak{J}(u)=\int_{-\infty}^u\big([\del_uA^{\dr}_{\ext,b},A^{dr\,b}_{\ext}]-r^2J^{\dr}_{\ext}{}^r\big)\big|_{\mathcal{I}^+}du'
\end{equation}
are the colours carried by the gluon field along the two segments of the Wilson lines and by crossing hard particles. The memory along the frame $\mathcal{N}_a+\mathcal{R}_a$ is thus the soft part of the generator of reorientations at all $t$ and $r_{\rm lab}$, while $\mathcal{N}_a-\mathcal{R}_a$ fixes the Goldstone mode, assuming a round lab in $4D$.

For any window, the memories on the boundary and along the frame are exactly related
\begin{equation}\label{eq:closure}
    \big[A^{\dr}_{\ext,a}|_{\del\Sigma_t}\big]^{t^+}_{t^-}=\big[\mathcal{N}_a\big]^{u^+}_{u^-}-\big[\mathcal{R}_a\big]^{t^+}_{t^-},
\end{equation}
\begin{equation} \nabla^a\mathcal{B}_a=\nabla^a\Big(\big[\mathcal{N}_a\big]^{u^+}_{u^-}+\big[\mathcal{R}_a\big]^{t^+}_{t^-}\Big)+h
\end{equation}
with $h=-[\mathfrak{j}]^{u^+}_{u^-}-[\mathfrak{J}]^{u^+}_{u^-}-\mathfrak{j}_\Gamma$.
For source-free radiation at linear order over all times, $\mathcal{B}_a=0$ and $h=0$, so that $[\mathcal{R}_a]=-\mathcal{N}_a$ and $[A^{\dr}_{\ext,a}]=2\mathcal{N}_a$, the factor observed in~\cite{Araujo-Regado:2024dpr}. In the ordered limit, $\mathcal{R}_a\to0$, $h\to0$ and $H\to\mathbb{I}$, so that $\mathcal{B}_a$, the shift of the Goldstone and $\mathcal{N}_a$ coincide, $\mathcal{M}$ becomes the asymptotic colour memory, and there is no factor of two. This limit does not commute with $t^\pm\to\pm\infty$ at fixed $r_{\rm lab}$~\cite{Herdegen:2023qdw}.

\section{Finite-Distance Soft Factor and Soft Theorems}

We express the gradient part of $\mathcal{B}$ as
\begin{equation}
     \mathcal{B}^{\rm grad}_b=\nabla_bs.
\end{equation}
From the balance equation \eqref{eq:balance_YM}, this implies
\begin{equation}
    \nabla^2 s=\left[r_{\rm lab}^2F^{\dr}_{\ext,tr}\right]^{t^+}_{t^-}-\mathfrak{j}_\Gamma.
\end{equation}
Inverting $\nabla^2$ on $\del\Sigma$ gives
\begin{equation}\label{eq:soft_factor}
    s(\hat{x})=\frac{1}{4\pi}\int_{\del\Sigma}\ln(1-\hat{x}\cdot\hat{y})\left([r_{\rm lab}^2F^{\dr}_{\ext,tr}]^{t^+}_{t^-}-\mathfrak{j}_\Gamma\right)(\hat{y}),
\end{equation}
which we call the \textit{finite-distance soft factor}, a terminology justified shortly.

In the open lab, nothing is imposed on $\Gamma$, so we can use global asymptotic scattering states in perturbation theory as usual. Assuming the dressed operators can be renormalised consistently, we build these states by acting purely with dressed parton creation operators with $\omega>0$ on the unique global vacuum, so that the soft gluon, $\lim_{\omega\to0}(-i\omega)A^{\rm dr}(\omega)$, remains in the vacuum. The resulting partial vacua $\ket{\rm in},\ket{\rm out}$ are gauge-invariant, however, dressing frame-dependent; a change of frame changes the split between dressed matter and gluon degrees of freedom and thereby the notion of what the soft gluon is \cite{Woods:2026seym}. This again is a manifestation of subsystem relativity, cf.~\cite{AliAhmad:2021adn,Hoehn:2025pmx,Hoehn:2023ehz,Stokes:2020guf,BTH,Chen:2026kui}. 

Assuming further that the frame-dependent electric corner charges $Q_\rho$ can be consistently renormalised in the global theory, cf.~\cite{Araujo-Regado:2026ohy,Fewster:2026svl}, one may show \cite{Woods:2026seym} that the balance law \eqref{eq:chargebalance_split} is recovered as the Ward identity for the electric corner symmetries in~\eqref{eq:cornersymmetry}, 
\begin{equation}
    \bra{\rm out}Q_\rho(t^+)-Q_\rho(t^-)\ket{\rm in}=\bra{\rm out}\mathcal{S}_\rho +\mathcal{H}_\rho\ket{\rm in}\,.
\end{equation}
To connect with soft factors, we restrict to states in which the l.h.s.\ vanishes, so that
\begin{equation}\label{eq:ward_finite}
    \braket{\mathrm{out}|\mathcal{S}_\rho|\mathrm{in}}=-\braket{\mathrm{out}|\mathcal{H}_\rho|\mathrm{in}}.
\end{equation}
 Taking $t^\pm\to\pm\infty$ at fixed $r_{\rm lab}$, this is the case, for example, when the in-out-states are in the vacuum of the gluons $A^{\rm dr}$.
Unlike the asymptotic case, no antipodal matching is needed.

At leading order in $g_{YM}$, $\mathfrak{j}_\Gamma$ is the colour carried across $\Gamma$ by the  hard particles. For wavepackets prepared in a region of size $a\ll r_{\rm lab}$ with momenta $p\gg1/a$, outgoing and incoming particles cross at $\hat{x}_k=\eta_k\hat{p}_k$ for $\eta_k=\pm 1$, up to $\mathcal{O}(a/r_{\rm lab},1/pa)$. Since $\mathcal{S}_\rho$ involves only the gradient part of $\mathcal{B}$, and this holds for every $\rho$,
\begin{equation}\label{eq:finite_soft}
\begin{split}
\braket{\mathrm{out}|\,\mathcal{B}^{\rm grad}_b(\hat{x})\,|\mathrm{in}}=\nabla_bs\braket{\mathrm{out}|\mathrm{in}},\\
s=-\sum_k\eta_k\frac{{q}_k}{4\pi}\ln(1-\eta_k\hat{x}\cdot\hat{p}_k),
\end{split}
\end{equation}
where $q_k=g_{YM}^2q_k^aT^a$ is the colour charge operator of the $k$th hard particle. As in Weinberg's theorem, this is fixed by the hard data alone, but here massive particles enter via their crossing points, rather than their velocities. The two agree for outgoing massless particles. Physically, $\nabla s$ is the time-integrated divergence-free part of the tangential magnetic field on the walls (up to a factor and rotation), which magnetometers on $\Gamma$ would record.

Since $\mathcal{B}_b=\tilde{F}^{\dr}_{\ext,br}(\omega=0)$, to which free radiation does not contribute at fixed $r_{\rm lab}$, \eqref{eq:finite_soft} is a statement about the static response of the walls to the time-integrated current, the time-integrated radial Amp\`ere law~\cite{Bieri:2013hqa,Winicour:2014ska}, rather than about the emission of soft quanta. It mixes the incoming and outgoing soft radiation with the Coulomb fields, and so is weaker than Weinberg's theorem. For massless charges, it is the finite-radius conservation law of~\cite{Mirbabayi:2016xvc} integrated over all times.

The soft quanta appear at non-zero frequency: for massive charges with velocities $\vec{v}_k$, with $1/[(1-v_k^2)r_{\rm lab}]\ll\omega\ll1/a$ and away from crossing points, the matrix elements of $\tilde{F}^{\dr}_{\ext,br}(\omega)$ are $e^{i\omega r_{\rm lab}}\nabla_bs_\infty\braket{\mathrm{out}|\mathrm{in}}$, up to $\mathcal{O}(1/[(1-v_k^2)\omega r_{\rm lab}])$, with Weinberg's factor $s_\infty=-\sum_k\eta_k\frac{q_k}{4\pi}\ln(1-\hat{x}\cdot\vec{v}_k)$, while $\omega\to0$ at fixed $r_{\rm lab}$ gives $s$, with
\begin{equation}\label{eq:scoul}
    s=s_\infty+s_{\rm Coul},\qquad s_{\rm Coul}=-\sum_k\eta_k\frac{q_k}{4\pi}\ln\frac{1-\eta_k\hat{x}\cdot\hat{v}_k}{1-\hat{x}\cdot\vec{v}_k},
\end{equation}
from the boosted Coulomb fields of the charges on the walls.

So far, the hard particles were the usual asymptotic states which are created and removed at $t\to\pm\infty$. If we consider the correlator constructed from the particles at their crossing points on the lab, extrinsically dressed for gauge invariance, $\psi_{\rm ext}^{\rm dr}(\hat{x}_k)=U_{\rm ext}(\hat{x}_k)^{-1}\psi(\hat{x}_k)$, then its 
$1/\omega$ pole can only come from the null rays, so that for
\begin{equation}\label{eq:ext_op}
    \Psi=\prod_{\rm out}\psi^{\dr}_{\ext}(\hat{x}_k)\prod_{\rm in}\bar{\psi}^{\dr}_{\ext}(\hat{x}_k)
\end{equation}
one has in the global vacuum \cite{Woods:2026seym}
\begin{align}\label{eq:ext_soft}
\lim_{\omega\to0}\omega&\braket{\mathrm{a}_\alpha(\omega\hat{x})\Psi}\\
    &=-\sum_k\eta_kq_k\frac{\vec{\varepsilon}^{\,\alpha*}\cdot\hat{x}_k}{1-\hat{x}\cdot\hat{x}_k}\braket{\Psi}
    =-4\pi\,\vec{\varepsilon}^{\,\alpha*}\cdot\nabla s\braket{\Psi}, \notag
\end{align}
where $\mathrm{a}_\alpha(\vec{k})$ annihilates a gluon of momentum $\vec{k}$ and polarisation $\vec{\varepsilon}^{\,\alpha}$. Thus, $s$ is the soft factor of the charges along these rays, as $s_\infty$ is in Weinberg's theorem. Since each null ray crosses every sphere $r\geq r_{\rm lab}$ at the same angle, this holds at any radius. Under large gauge transformations at $\mathcal{I}^+_-$, which act on the lab as reorientations, $\psi^{\dr}_{\ext}(\hat{x}_k)\mapsto h(\hat{x}_k)^{-1}\psi^{\dr}_{\ext}(\hat{x}_k)$. The divergence of \eqref{eq:ext_soft}, smeared with $\rho$, is the corresponding Ward identity: the soft charge cancels the charge $\sum_k\eta_k\Tr(\rho(\hat{x}_k)q_k)$ of $\Psi$. Here the finite-distance triangle thus closes. Soft factors are known to depend on the dressing of charged states~\cite{Gabai:2016kuf,Kapec:2017tkm,He:2024skc}, and a null Wilson line gives the soft dressing of a massless charge at $\mathcal{I}^+$~\cite{Nguyen:2023ibj}, which the extrinsic frame extends to massive charges through their crossing points.

Physical amplitudes instead carry each hard charge beyond the walls along its actual trajectory, rather than the null ray; this choice of Wilson line turns $s$ into Weinberg's $s_\infty=s-s_{\rm Coul}$. 

In Maxwell theory, the memory along the frame obeys \eqref{eq:finite_soft} with no corrections: \eqref{eq:Qframe} at $t\to\pm\infty$, with the lab empty at both ends, gives $\braket{\mathrm{out}|(\mathcal{N}_b(\infty)+[\mathcal{R}_b])^{\rm grad}|\mathrm{in}}=\nabla_bs\braket{\mathrm{out}|\mathrm{in}}$, with the Coulomb and incoming soft parts $\braket{[\mathcal{R}_b]^{\rm grad}}=\nabla_bs_{\rm Coul}+\frac{1}{2}\nabla_b s_\infty$ carried by the Wilson lines. The matching condition of the asymptotic analysis is thus carried by the change of frame, as it is by the dressings of the states in~\cite{Mirbabayi:2016xvc}.

On a finite window, $Q_\rho(t^\pm)$ depend on the state inside the lab, and there is no soft factor. In the ordered limit with antipodal matching, they give the asymptotic Ward identity, equivalent to Weinberg's theorem~\cite{He:2015zea,Strominger:2017zoo}.

\section{Conclusion}
We have constructed a finite-distance avatar of the infrared triangle in non-Abelian gauge theory using the dressing fields required for gauge invariance without introducing new global degrees of freedom. The asymptotic triangle is recovered in the ordered limit of $r_{\rm lab}\to\infty$, then $u^\pm\to\pm\infty$. 

At finite distance, the memory at $\mathcal{I}^+$ separates, and each edge holds only in specific regimes, as summarised in Table \ref{tab:regimes}.
Beyond leading order, the split into soft and hard parts depends on the frame, and the extrinsic frame is the natural choice as it reproduces the nonlinear term of the asymptotic constraint \cite{He:2015zea} in the ordered limit. These results hold classically, and the balance law and Ward identity hold as operator statements to all orders in Maxwell theory and in Yang-Mills theory if the dressed operators can be renormalised, while the comparison with the soft gluon factor holds at tree level.

In future, we would extend these results to other theories, most notably gravity, to study arbitrary subregions, deepening our understanding of black hole entropy and soft hair, as well as supersymmetric theories  which possess an asymptotic infinite-dimensional algebra of fermionic charges. Links to celestial holography and Carrollian limits could also prove fruitful.

\section{Acknowledgments}
\begin{acknowledgments}
The authors would like to thank Gonçalo Ara\'ujo-Regado for collaboration during early stages of this work. 
P.A.H.\ and F.S.\ are supported by funding from the Okinawa Institute of Science and Technology Graduate University. This work was made possible through the support of the WOST, WithOut SpaceTime project \href{https://withoutspacetime.org}{(https://withoutspacetime.org)}, supported by Grant ID\#~63683 from the John Templeton Foundation (JTF). The opinions expressed in this work are those of the authors and do not necessarily reflect the views of the John Templeton Foundation. J.W.\ is supported by the Swiss National Science Foundation under grant number 200021\_219267. J.W.\ would like to thank the Ramsay Centre for Western Civilisation for its support. J.W.\ is grateful for the hospitality of the Qubits and Spacetime Unit at the Okinawa Institute of Science and Technology, at which part of this project was completed during an internship. The derivation of the results and writing of the article were done without AI help.
\end{acknowledgments}

\bibliography{refs}

\end{document}